\documentclass[a4paper,11pt]{article}
\usepackage{pos}
\newcommand{\micromegas}{\texttt{micrOMEGAs}}
\newcommand{\feynrules}{\texttt{FeynRules}}

\title{Exotic charged multiplets and millicharged dark matter}
\ShortTitle{Exotic multiplets and millicharged dark matter}

\author[a]{E. Castillo-Ruiz}
\author*[a]{G. Gambini}
\author[b]{V. Pleitez}
\author[a]{O. P. Ravinez}

\affiliation[a]{Facultad de Ciencias, Universidad Nacional de Ingenier\'ia (UNI),\\
Av. T\'upac Amaru s/n, R\'imac 15333, Lima, Peru}
\affiliation[b]{Instituto de F\'isica Te\'orica, Universidade Estadual Paulista (UNESP),\\
Rua Dr. Bento Teobaldo Ferraz 271, Barra Funda, S\~ao Paulo-SP 01140-070, Brazil}

\emailAdd{ocastillo@uni.edu.pe}
\emailAdd{guillermo.rivera.g@uni.edu.pe}
\emailAdd{v.pleitez@unesp.br}
\emailAdd{opereyra@uni.edu.pe}

\abstract{We study a scalar electroweak triplet whose charges follow from a generalized Gell-Mann--Nishijima construction rather than from dark-photon kinetic mixing. Familiar left-right, 3-3-1, and left-right 3-3-1 models illustrate other embeddings of the electric-charge operator. For the Standard Model embedding, the triplet has charges $(1+\kappa,2+\kappa,\kappa)$, and its lightest component serves as a millicharged dark-matter candidate for $|\kappa|\ll1$. Including annihilation and co-annihilation in the thermal freeze-out calculation, we show that this candidate can explain the observed dark matter relic density of the Universe.}

\FullConference{43rd International Conference on High Energy Physics (ICHEP 2026)\\
Natal, Brazil\\
July 30 - August 5, 2026}
\begin{document}
\maketitle

\section{Introduction}

The gravitational evidence for dark matter (DM) is compelling, but its particle identity remains unknown. Although DM is normally assumed to be electrically neutral, particles with a small charge $q=\kappa e$ remain an interesting possibility. In some models, kinetic mixing with a dark $U(1)$ gauge field can generate a small coupling to the ordinary photon \cite{Holdom:1985ag}. Here the electric millicharge follows directly from the hypercharge of a scalar triplet added to the Standard Model (SM).

The generalized Gell-Mann--Nishijima construction of Ref. \cite{Castillo-Ruiz:2025tbg} provides a framework for comparing charge operators in different gauge groups. The electroweak example studied here uses the usual relation $Q=T^3+Y/2$. Choosing $Y/2=1+\kappa$ gives a millicharge to the $T^3=-1$ component. We summarize the charge construction, scalar sector, component interactions, and the annihilation and co-annihilation processes relevant for thermal freeze-out.

\section{Scalar triplet and charge assignment}

The charge operator is a linear combination of diagonal generators and Abelian charges. Well-known examples are
\begin{align}
 SU(2)_L\otimes SU(2)_R\otimes U(1)_{B-L}:&\quad
 Q=T_{3L}+T_{3R}+\frac{B-L}{2},\nonumber\\
 SU(3)_c\otimes SU(3)_L\otimes U(1)_N:&\quad
 Q=T_{3L}+\beta T_{8L}+N,\nonumber\\
 SU(3)_c\otimes SU(3)_L\otimes SU(3)_R\otimes U(1)_X:&\quad
 Q=T_{3L}+T_{3R}+\beta(T_{8L}+T_{8R})+X.
 \label{eq:charge-examples}
\end{align}
%where $\beta=\pm \sqrt{3}, \pm 1/\sqrt{3}$. 
The first relation identifies the Abelian generator with $B-L$ in left-right models \cite{Marshak:1980}; the second is the usual 3-3-1 operator (the Abelian charge is also denoted $X$) \cite{Diaz:2005}; and the third occurs in left-right extensions of 3-3-1 theories \cite{Franco:2016}. These examples motivate treating the coefficients of diagonal generators as representation-independent parameters.

For an $SU(2)_L\otimes U(1)_Y$ theory, write the charge operator in an arbitrary triplet representation as
\begin{equation}
 Q=\alpha_3 T^3+\frac{Y}{2},\qquad
 Q(\mathbf{3},Y)=\begin{pmatrix}Y/2\\ \alpha_3+Y/2\\-\alpha_3+Y/2\end{pmatrix},
 \label{eq:general-charge}
\end{equation}
where the ordering is chosen so that $T^3=\operatorname{diag}(0,1,-1)$. Setting $Y/2=\alpha_3+\kappa$ gives
\begin{equation}
 Q(\mathbf{3},Y)=\begin{pmatrix}\alpha_3+\kappa\\2\alpha_3+\kappa\\\kappa\end{pmatrix}.
 \label{eq:charges}
\end{equation}
For the SM electroweak embedding, $\alpha_3=1$, and the scalar multiplet
$\Phi=(\phi_1,\phi_2,\phi_3)^T$ therefore has charges
$(1+\kappa,2+\kappa,\kappa)$. For generic nonzero $|\kappa|\ll1$, the hypercharge assignment requires equal numbers of $\Phi$ and $\Phi^\dagger$ in every renormalizable interaction. 

With the SM Higgs doublet $H$ and $\tau^a=\sigma^a/2$, the scalar potential is \cite{Jurciukonis:2024cdy}
\begin{align}
 V={}&-\mu_H^2H^\dagger H+\lambda_H(H^\dagger H)^2+m_\Phi^2\Phi^\dagger\Phi
 +\lambda_1(\Phi^\dagger\Phi)^2+\lambda_2(H^\dagger H)(\Phi^\dagger\Phi)\nonumber\\
 &+\lambda_3\sum_{a=1}^3(H^\dagger\tau^aH)(\Phi^\dagger T^a\Phi)
 +\lambda_4\sum_{a=1}^3(\Phi^\dagger T^a\Phi)^2 .
 \label{eq:potential}
\end{align}
The two bilinears in the $\lambda_3$ term have zero hypercharge and each transforms as an $SU(2)_L$ triplet. Their contraction is a gauge singlet. In the equivalent traceless matrix representation,
\[
 \Delta=\begin{pmatrix}
 \phi_1/\sqrt{2} & -\phi_2\\
 \phi_3 & -\phi_1/\sqrt{2}
 \end{pmatrix},\qquad
 \sum_{a=1}^3(H^\dagger\tau^aH)(\Phi^\dagger T^a\Phi)
 =\tfrac12(H^\dagger H)\operatorname{Tr}(\Delta^\dagger\Delta)
 -H^\dagger\Delta^\dagger\Delta H .
\]
This is the matrix form of the portal interaction in Eq. \eqref{eq:potential}, using the triplet representation of Ref. \cite{Arhrib:2011uy}.

We take $\langle\Phi\rangle=0$. In unitary gauge, $H=(0,(v+h)/\sqrt2)^T$, the tree-level masses are
\begin{equation}
 m_1^2=m_\Phi^2+\frac{\lambda_2v^2}{2},\quad
 m_2^2=m_1^2-\frac{\lambda_3v^2}{4},\quad
 m_3^2=m_1^2+\frac{\lambda_3v^2}{4}.
 \label{eq:masses}
\end{equation}
Thus $\lambda_3<0$ selects $\phi_3$ as the lightest triplet state at tree level. In the matrix representation, the covariant derivative is
\begin{equation}
 D_\mu\Delta=\partial_\mu\Delta-ig[W_\mu,\Delta]
 -ig'(1+\kappa)B_\mu\Delta,\qquad W_\mu=W_\mu^a\tau^a.
 \label{eq:triplet-covariant}
\end{equation}
The commutator gives the $SU(2)_L$ action on the triplet
\cite[Eq.~(2.3)]{Arhrib:2011uy}, and the Abelian term uses $Y/2=1+\kappa$.
Expanding $D_\mu\Delta$ in the same basis as $\Delta$ defines the component derivatives,
\[
 D_\mu\Delta=\begin{pmatrix}
 D_\mu\phi_1/\sqrt{2} & -D_\mu\phi_2\\
 D_\mu\phi_3 & -D_\mu\phi_1/\sqrt{2}
 \end{pmatrix}.
\]
Using $W_\mu^\pm=(W_\mu^1\mp iW_\mu^2)/\sqrt{2}$, we obtain in the electroweak mass basis
\begin{align}
 D_\mu\phi_1={}&
 \left[\partial_\mu-ie(1+\kappa)A_\mu
 +i\frac{g}{c_W}(1+\kappa)s_W^2Z_\mu\right]\phi_1
 -ig(W_\mu^+\phi_3+W_\mu^-\phi_2),\nonumber\\
 D_\mu\phi_2={}&
 \left[\partial_\mu-ie(2+\kappa)A_\mu
 -i\frac{g}{c_W}\bigl(1-(2+\kappa)s_W^2\bigr)Z_\mu\right]\phi_2
 -igW_\mu^+\phi_1,\nonumber\\
 D_\mu\phi_3={}&
 \left[\partial_\mu-ie\kappa A_\mu
 +i\frac{g}{c_W}(1+\kappa \, s_W^2)Z_\mu\right]\phi_3
 -igW_\mu^-\phi_1 .
 \label{eq:covariant}
\end{align}
The photon coupling of $\phi_3$ is proportional to $\kappa$, while its $Z$ and charged-current couplings remain of weak strength as $\kappa\to0$. In particular, tree-level $Z$ exchange contributes to elastic nuclear scattering. The Higgs coupling relevant for annihilation is $\lambda_\chi=\lambda_2+\lambda_3/2$, obtained by expanding Eq. \eqref{eq:potential}.

\section{Thermal abundance}

\begin{figure}[t]
 \centering
 \includegraphics[width=\textwidth,clip]{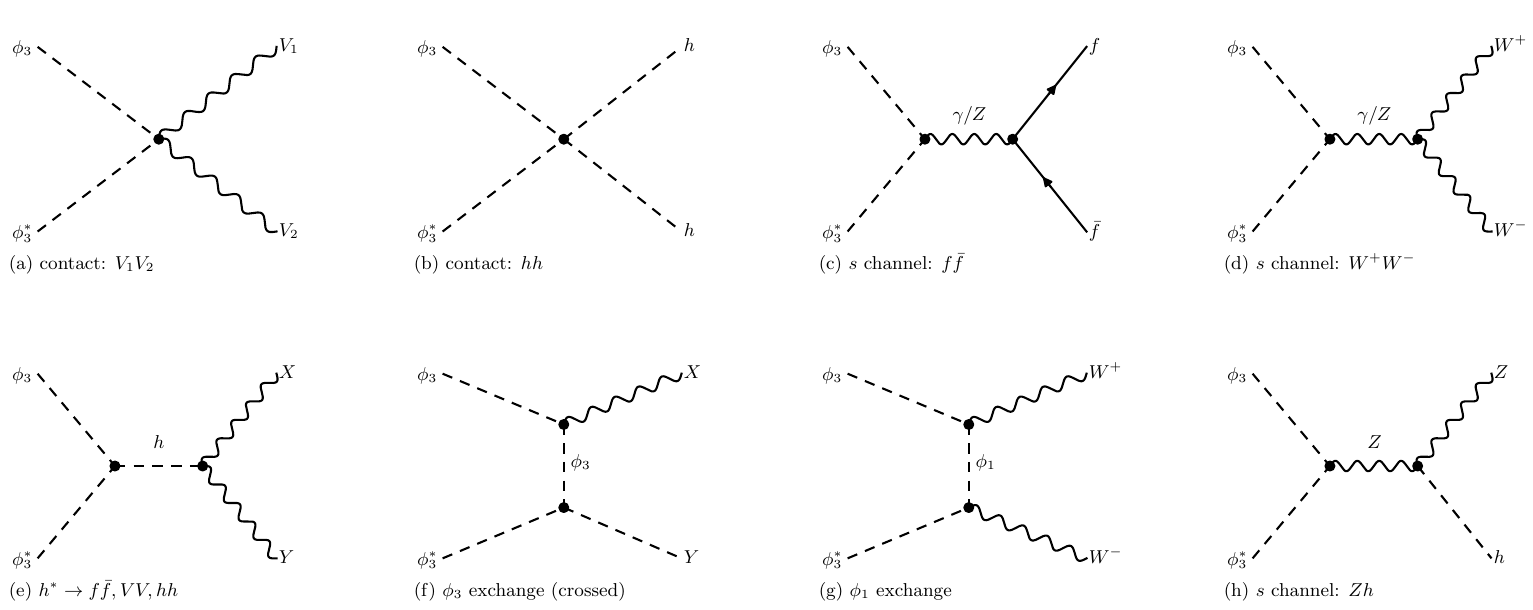}
 \caption{Tree-level structures for $\phi_3\phi_3^\ast$ annihilation. Here
 $V_{1,2}=\gamma,Z,W^\pm$ with charge-conserving pairs. In panel (e), $X\,Y$
 denotes $f\bar f$, $W^+W^-$, $ZZ$, or $hh$ as appropriate. Panel (f)
 represents both crossed diagrams and covers $\gamma\gamma$, $\gamma Z$,
 $ZZ$, $hh$, $\gamma h$, and $Zh$ with the corresponding line types.}
 \label{fig:annihilation}
\end{figure}

The complete on-shell two-body tree-level annihilation structures for
$\phi_3\phi_3^\ast$ are displayed in Fig. \ref{fig:annihilation}. The allowed final states are
$f\bar f$, $\gamma\gamma$, $\gamma Z$, $ZZ$, $W^+W^-$, $hh$, $\gamma h$, and $Zh$.
For $f\bar f$, the $s$ channel contains $\gamma$, $Z$, and (for massive fermions) $h$ exchange.
The neutral pairs $\gamma\gamma$, $\gamma Z$, and $ZZ$ receive the gauge contact term and crossed
$\phi_3$ exchange; $ZZ$ also receives $h$ exchange. The $W^+W^-$ amplitude contains the gauge
contact term, $s$-channel $\gamma/Z/h$, and the single charge-allowed $\phi_1$ exchange.
Finally, $hh$ has contact, $s$-channel $h$, and crossed $\phi_3$ contributions; $\gamma h$ is
generated by crossed $\phi_3$ exchange, while $Zh$ also has an $s$-channel $Z$. 

Let's define
$Y_3=(n_{\phi_3}+n_{\phi_3^*})/s$ and $x=m_3/T$. The abundance equation is
\begin{equation}
 \frac{dY_3}{dx}=-\frac12\sqrt{\frac{\pi}{45G_N}}
 \frac{g_*^{1/2}m_3}{x^2}\langle\sigma_{3\bar3}v_{\rm M}\rangle
 (Y_3^2-Y_{3,{\rm eq}}^2),
 \label{eq:single-boltzmann}
\end{equation}
where the factor $1/2$ follows because the yield counts both particles and antiparticles. The thermal average is evaluated with the relativistic expression of Ref. \cite{Gondolo:1990dk}.

\begin{figure}[t]
 \centering
 \includegraphics[width=\textwidth,clip]{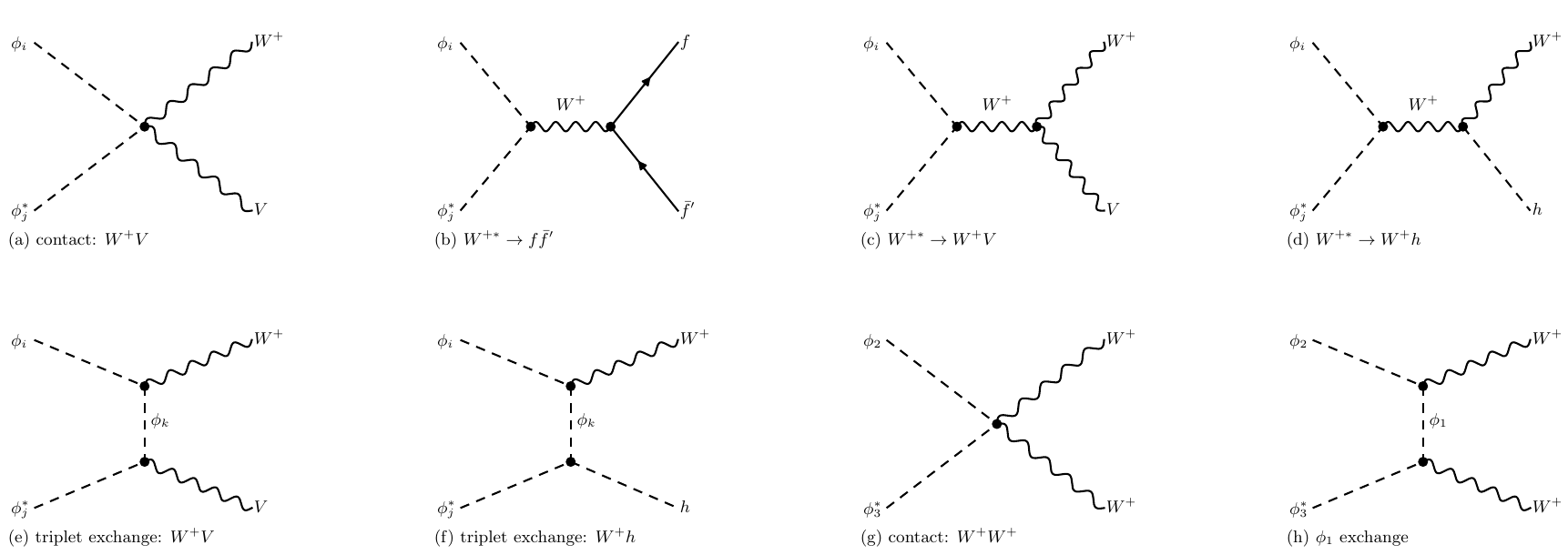}
 \caption{Off-diagonal co-annihilation structures. For panels (a)--(f),
 $(i,j)=(1,3)$ or $(2,1)$ and $V=\gamma,Z$; both crossed scalar-exchange
 diagrams are included when allowed. Panels (g) and (h) are specific to
 $\phi_2\phi_3^\ast\to W^+W^+$. Charge-conjugate processes are implicit.}
 \label{fig:coannihilation}
\end{figure}

The single-component equation is insufficient when $\phi_1$ and $\phi_2$ remain populated.
Besides the diagonal $\phi_i\phi_i^\ast$ reactions, which have the structures of
Fig. \ref{fig:annihilation} with component-dependent charges and exchanged masses, the
off-diagonal co-annihilations are
\begin{align}
 \phi_1\phi_3^\ast,\ \phi_2\phi_1^\ast
 &\longrightarrow W^+\gamma,\ W^+Z,\ W^+h,\
 u_a\bar d_b,\ \nu_a\ell_a^+,\nonumber\\
 \phi_2\phi_3^\ast&\longrightarrow W^+W^+ ,
 \label{eq:coann-channels}
\end{align}
together with their charge conjugates. Their contact, $s$-channel, and triplet-exchange
structures are shown in Fig. \ref{fig:coannihilation}. Charge conservation fixes the
admissible internal component in each crossed diagram; quark charged currents also carry
the appropriate CKM matrix element.

Assuming rapid interconversion and vanishing particle--antiparticle asymmetry, define
\begin{equation}
 w_i=\frac{m_i^2K_2(m_i/T)}{m_3^2K_2(m_3/T)},\qquad
 W=\sum_{i=1}^3w_i,\hspace{1cm}
 \langle\sigma_{\rm eff}v\rangle=\frac{1}{2W^2}
 \sum_{i,j=1}^3w_iw_j\langle\sigma_{i\bar j}v_{\rm M}\rangle .
 \label{eq:sigma-effective}
\end{equation}
The total yield satisfies \cite{Griest:1990kh,Edsjo:1997bg}
\begin{equation}
 \frac{dY_{\rm tot}}{dx}=-\sqrt{\frac{\pi}{45G_N}}
 \frac{g_*^{1/2}m_3}{x^2}\langle\sigma_{\rm eff}v\rangle
 (Y_{\rm tot}^2-Y_{{\rm tot,eq}}^2),\qquad
 Y_{{\rm tot,eq}}=WY_{3,{\rm eq}} .
 \label{eq:total-boltzmann}
\end{equation}
For non-relativistic species, $w_i\simeq(1+\Delta_i)^{3/2}e^{-x\Delta_i}$,
where $\Delta_i=(m_i-m_3)/m_3$ is fixed by Eq. \eqref{eq:masses}. 

\begin{figure}
    \centering
    \includegraphics[width=0.7\linewidth]{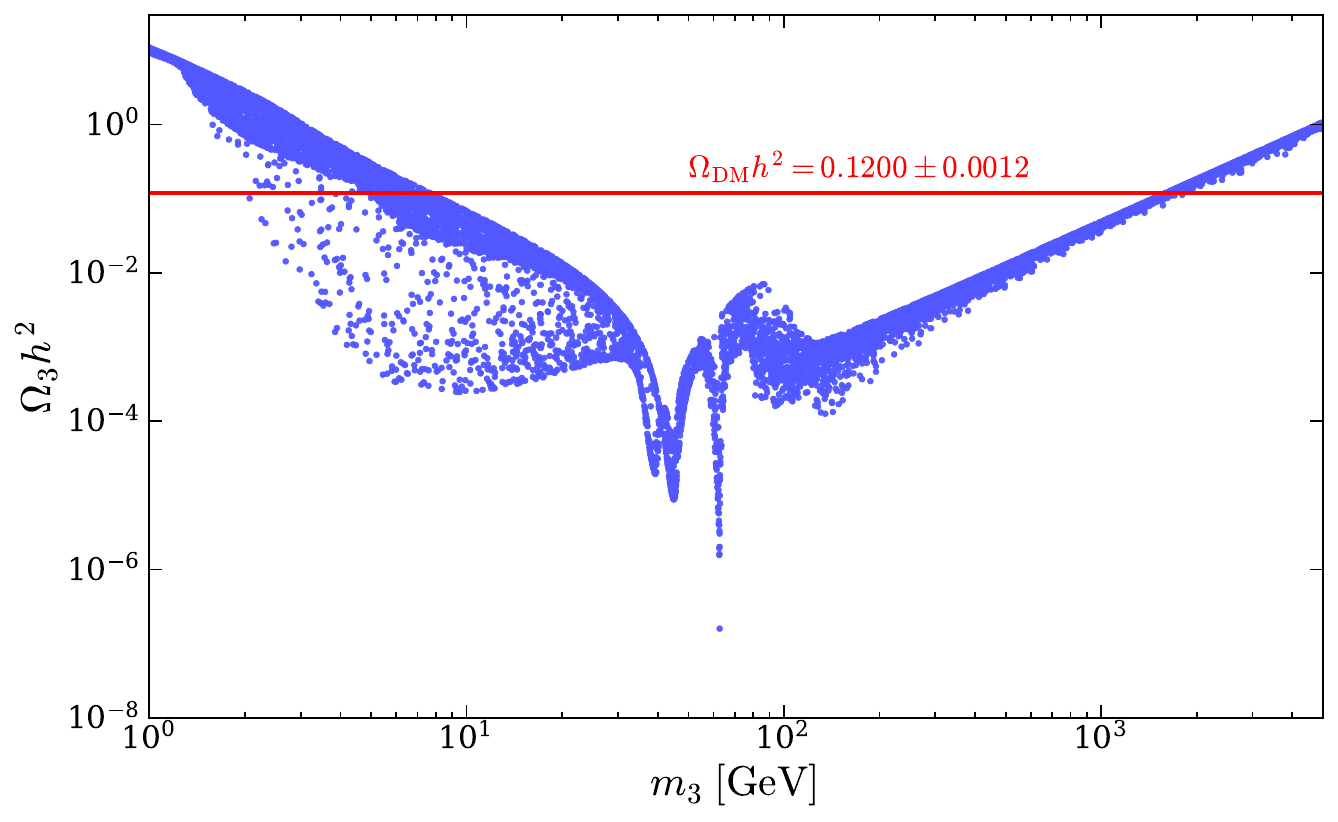}
    \caption{Total relic density of $\phi_3$ and $\phi_3^*$. For this scan we have used $\kappa=10^{-6}$, $\lambda_X\in [-1,1]$, $\lambda_3\in [-2,-10^{-4}]$, and $\lambda_1, \lambda_4 \in [0,1]$. In red Planck's measurement of dark matter density \cite{Planck:2018vyg}.}
    \label{fig:relic-density}
\end{figure}

We implemented our model using \feynrules \cite{Alloul:2013bka} and calculated the dark matter relic density using \micromegas \cite{Belanger:2026asz}. The results of our parameter scan are shown in Fig. \ref{fig:relic-density}.

\section{Conclusions}

The generalized charge operator places the Standard Model triplet construction in the same
group-theoretic language used by left-right and 3-3-1 theories. It yields the charge pattern
$(1+\kappa,2+\kappa,\kappa)$ without photon--dark-photon kinetic mixing. For $\lambda_3<0$,
$\phi_3$ is the lightest state and is stabilized by triplet number. Its freeze-out is not controlled
by $\kappa$ alone: neutral and charged weak currents, the Higgs portal, and the co-annihilations
of Fig. \ref{fig:coannihilation} all contribute. Having established that the model successfully reproduces the observed dark matter relic density via thermal freeze-out, future work will explore its implications for direct and indirect detection, as well as potential collider signatures. 

\section*{Acknowledgments}
The authors acknowledge partial support from Universidad Nacional de Ingenier\'ia through grant FC-A-PFR-06-2026. E.C.-R. also acknowledges partial support from ICTP-SAIFR under process 2021/14335-0. 

\bibliographystyle{unsrt}
\bibliography{refs}

\end{document}